\pdfoutput=1
\documentclass{aastex701}

\newcommand{\msun}{\ensuremath{M_\odot}}
\newcommand{\rsun}{\ensuremath{R_\odot}}
\newcommand{\teff}{\ensuremath{T_{\rm eff}}}
\newcommand{\logg}{\ensuremath{\log g}}

\shorttitle{The companion of J0008+0128 need not be supermassive}
\shortauthors{Stevenson}

\begin{document}

\title{The dark companion of J0008+0128 need not be a supermassive neutron star}

\author[orcid=0000-0002-6100-537X]{Simon Stevenson}
\affiliation{Centre for Astrophysics and Supercomputing, Swinburne University of Technology, Hawthorn, VIC 3122, Australia}
\affiliation{ARC Centre of Excellence for Gravitational Wave Discovery (OzGrav), Australia}
\email[show]{spstevenson@swin.edu.au}

\begin{abstract}
\citet{Zhao2026} report J0008+0128 (Gaia DR3 2546630699873483008), a red giant in a 1218\,d orbit with a dark companion of mass $M_2=2.20^{+0.14}_{-0.13}$\,\msun, which they interpret as a likely supermassive neutron star. The mass function is precise, so their adopted giant mass, $M_1=1.67\pm0.15$\,\msun, sets the central value of the companion mass and the inclination sets its upper tail. The quoted uncertainties on both masses are too small: they treat five estimates that share one radius and one inclination as independent. In addition, the giant is probably lighter: Kepler giants with similar parameters have median asteroseismic masses of 1.23--1.26\,\msun, consistent with two APOGEE DR17 catalogue masses for this giant: 1.22\,\msun\ from carbon and nitrogen abundances (DistMass) and 1.15\,\msun\ from isochrones (StarHorse). With $M_1=1.25\pm0.15$\,\msun, $M_2=1.89^{+0.27}_{-0.16}$\,\msun, with 31\% and 9\% chances of exceeding 2.0 and 2.3\,\msun. This mass is comparable to that of Gaia NS1; a supermassive neutron star is possible but not required.
\end{abstract}


\section{What sets the companion mass}

\citet{Zhao2026} interpret the dark companion of the red giant J0008+0128, with $M_2=2.20^{+0.14}_{-0.13}$\,\msun, as a likely supermassive neutron star. They fit radial velocities jointly with Gaia DR2 and DR3 astrometry, finding period $P=1218\pm3$\,d, inclination $i=73^\circ\pm11^\circ$ and mass function $f(M)=0.587\pm0.017$\,\msun. They adopt a giant mass $M_1=1.67\pm0.15$\,\msun, a Bayesian combination of five values of $gR^2/G$ that use \logg\ from different pipelines and $R=5.39$\,\rsun\ from a spectral energy distribution fit at 1465\,pc, and combine the five companion masses in the same way. This Note argues that both masses are probably lower, and more uncertain, than quoted.

\begin{figure}[ht!]
\centering
\includegraphics[width=0.54\textwidth]{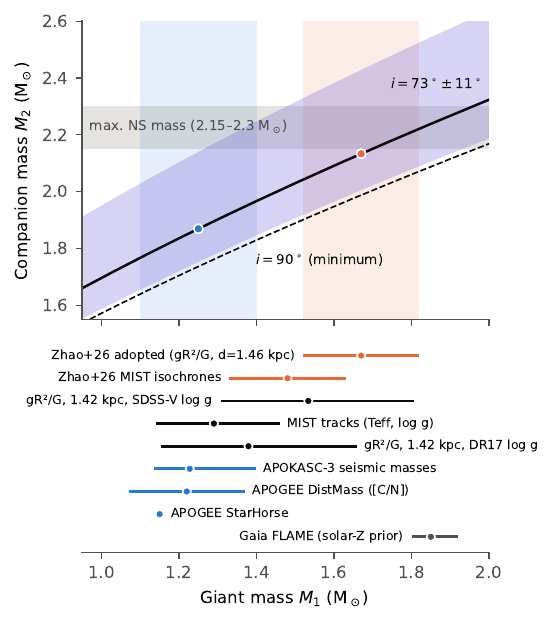}
\caption{Top: companion mass against giant mass for $f(M)=0.587$\,\msun\ at $i=73^\circ$ (solid), $62$--$84^\circ$ (violet band) and $90^\circ$ (dashed); the grey band is the maximum neutron star mass. Columns mark $M_1=1.25\pm0.15$\,\msun\ (blue, this note) and $1.67\pm0.15$\,\msun\ (orange, \citealt{Zhao2026}); points give $M_2$ at $i=73^\circ$. Bottom: individual giant-mass estimates (APOKASC-3: median and 16--84\% range).\label{fig:m1m2}}
\end{figure}

With $f(M)$ measured to 3\%, the giant mass sets the central value of $M_2$ and the inclination its upper tail (Figure~\ref{fig:m1m2}): the 0.5\,\msun\ spread of giant-mass estimates below moves $M_2$ by about 0.3\,\msun, and the 62--84$^\circ$ inclination range by $+0.27/{-0.12}$\,\msun\ at $M_1=1.25$\,\msun.

The quoted uncertainties are too small. The adopted masses match the inverse-variance weighted means of the five inputs, which assumes they are independent. They are not: all five giant masses share one radius, and all five companion masses share one inclination, whose uncertainty cannot average down. Propagating $M_1=1.67\pm0.15$\,\msun\ and $i=73^\circ\pm11^\circ$ directly gives $M_2=2.15^{+0.30}_{-0.16}$\,\msun, with a 28\% chance of exceeding 2.3\,\msun.

\section{A lighter giant}

The giant's APOGEE DR17 \citep{Abdurrouf2022} parameters are $\teff=4955$\,K, $\logg=3.144\pm0.024$, [M/H]$\,=-0.26$ and [C/N]$\,=-0.18$. Kepler giants with asteroseismic masses (APOKASC-3; \citealt{Pinsonneault2025}) within 80\,K, 0.07\,dex in \logg\ and 0.1\,dex in [Fe/H] of the giant's corrected parameters from each survey in Table S2 of \citet{Zhao2026}, and 0.1\,dex in DR17 [C/N], have median masses of 1.23--1.26\,\msun; at most 2\% exceed 1.67\,\msun. Two APOGEE DR17 value-added catalogues agree. DistMass \citep{StoneMartinez2024}, a neural network trained on asteroseismic masses, gives $M_1=1.22\pm0.15$\,\msun\ from the DR17 parameters without using a distance. StarHorse \citep{Queiroz2023}, which fits isochrones using the Gaia parallax, gives 1.15\,\msun\ at 1.32\,kpc. \citet{Zhao2026} obtain 1.45--1.52\,\msun\ by fitting MIST isochrones \citep{Dotter2016,Choi2016}, but at their corrected DR17 $\teff=4964\pm40$\,K the tracks reach the DR17 \logg\ at 1.29\,\msun; 1.45\,\msun\ needs $\teff\approx5000$\,K, and track masses change by about 0.4\,\msun\ per 100\,K.

The $gR^2/G$ mass scales as $d^2$ at fixed \logg. With the DR17 \logg\ it gives $M_1=1.48$\,\msun\ at 1465\,pc and 1.16--1.21\,\msun\ at the 1.30--1.32\,kpc preferred by DistMass and StarHorse. The corrected \logg\ values in Table S2 are 3.14--3.20 from APOGEE (DR17 and SDSS-V) and LAMOST medium-resolution spectra, but 3.27 and 3.30 from LAMOST low-resolution spectra, so their 1.67\,\msun\ requires both the larger distance and these higher values. Their joint-fit distance omits the parallax zero point: 1464.56\,pc is within 0.1\,pc of $1/\varpi$ for the Gaia DR3 \citep{GaiaDR3} parallax, and their fitted parallax offset is $0.00\pm0.03$\,mas. The \citet{Lindegren2021} zero point for this star, $-0.023$\,mas, gives $1.416\pm0.060$\,kpc and $M_1=1.38\pm0.26$\,\msun, or $1.53\pm0.25$\,\msun\ with the SDSS-V \logg; the APOKASC-3 medians barely depend on which APOGEE \logg\ is used.

Gaia DR3 FLAME gives $M_1=1.85$\,\msun\ from solar-metallicity tracks \citep{Creevey2023}, which bias the mass high at [M/H]$\,=-0.26$; its radius ($5.07$\,\rsun) with the DR17 \logg\ gives 1.31\,\msun.

Taking $M_1=1.25\pm0.15$\,\msun\ (the APOKASC-3 medians, with an uncertainty covering their 16--84\% ranges), $i=73^\circ\pm11^\circ$ and $f(M)=0.587\pm0.017$\,\msun, a Monte Carlo gives $M_2=1.89^{+0.27}_{-0.16}$\,\msun, at the low end of the 1.8--2.8\,\msun\ range \citet{Zhao2026} quote as spanning all estimates. $P(M_2>2.0\,\msun)=0.31$ and $P(M_2>2.3\,\msun)=0.09$, where 2.0\,\msun\ is their threshold for a supermassive neutron star and 2.3\,\msun\ the top of the maximum neutron star masses they quote; almost all draws above 2.3\,\msun\ have $i<62^\circ$. The conclusion does not rest on the APOKASC-3 masses: $M_1=1.30\pm0.20$\,\msun\ (MIST track masses, wider uncertainty) gives $P(M_2>2.3\,\msun)=0.11$, and the parallax-based $M_1=1.38\pm0.26$\,\msun\ gives 0.15 (0.22 with the SDSS-V \logg), compared with 0.28 for $M_1=1.67\pm0.15$\,\msun. A neutron star population prior would likely lower these $M_2$ values further \citep{Farr2020}.

Material accreted from the neutron star's progenitor would probably be nitrogen-rich, biasing the [C/N] mass upward, so the giant could be lighter still. The DistMass spectroscopic distance ($1.30\pm0.09$\,kpc), which follows from its lower mass at the DR17 \logg, agrees with StarHorse and is only 1--1.5$\sigma$ from 1.42--1.46\,kpc. Updating the APOKASC-3 prior with $gR^2/G$ at the corrected parallax and DR17 \logg\ gives $M_1=1.29\pm0.13$\,\msun\ and $M_2=1.91^{+0.27}_{-0.15}$\,\msun\ (1.34 and 1.94\,\msun\ with the SDSS-V \logg).

Asteroseismic masses of similar giants and public DR17 estimates favour $M_1\approx1.25$\,\msun\ and $M_2\approx1.9$\,\msun: a heavy neutron star in a wide, nearly circular orbit, like Gaia NS1 \citep{ElBadry2024}, rather than a supermassive one. Epoch astrometry from the imminent Gaia DR4 should fix the inclination and distance, and hence the giant's radius and mass.

\begin{acknowledgments}
I thank S. Wang and X. Zhao for comments on a draft. This research was funded in part by the Australian Research Council Centre of Excellence for Gravitational Wave Discovery (OzGrav; CE230100016).
\end{acknowledgments}

\begin{contribution}
AI disclosure: I used Claude (Anthropic; Claude Opus 5.5) to help retrieve and check catalogue values, run the calculations, write the figure code and draft the text; I verified all inputs and results.
\end{contribution}

The code and input values are available at \url{https://github.com/SimonStevenson/j0008-rnaas} (archived on Zenodo: \doi{10.5281/zenodo.24293381}).

\facilities{Gaia, Kepler, Sloan}

\software{NumPy, SciPy, Matplotlib, gaiadr3-zeropoint}


\end{document}